# Engineering rank and conditioning in programmable photonic spectrometers

**Yongqing Jiang[1†], Chunhui Yao[1,2†], Chia-Yi Lee[2], Kangning Xu[2], Kunyu Wu[1], Hao Deng[1], Tongyun Li[1], Ting Yan[2], Liang Ming[2], Yuxiao Ye[2], Richard Penty[1], and Qixiang Cheng[1,2,*]**

*[1]Electrical Engineering Division, Department of Engineering, University of Cambridge, Cambridge CB3 0FA, UK.*
*[2]GlitterinTech Ltd, Xuzhou 221000, China.*
*[†]These authors contributed equally.*
*[*]qc223@cam.ac.uk*

**Abstract**

Increasing the number of measurement configurations in a programmable photonic spectrometer does not necessarily increase the number of independently recoverable spectral channels or improve reconstruction stability. Here, we introduce an analytical framework for engineering the rank and conditioning of optical measurement matrices. By decomposing the measurement matrix into a physically defined spectral basis and a set of programmable coefficients, we establish how optical architecture and measurement configurations jointly determine spectral identifiability and noise sensitivity. We derive a design criterion for avoiding spectral aliasing and show how programmability enables independent optimization of the measurement matrix within each spectral subspace after fabrication. We experimentally validate these principles using a tunable microring resonator, a three-stage interferometric network, and a single photodetector. Although all 100 spectral subspaces exhibit full-column-rank measurement matrices, independent phase optimization reduces the worst-case column-normalized condition number from 285.41 to 20.24. Experimentally, we demonstrate the reconstruction of diverse spectral profiles (e.g., highly complex spectra with composite peak features) at 0.17-nm resolution over a bandwidth of nearly 100 nm simply using nonnegative least squares without any smoothness or sparsity priors. These results offer a promising route toward general-purpose, high-fidelity integrated spectroscopy.

## 1. INTRODUCTION

In an integrated photonic spectrometer, the optical circuit determines how much each wavelength contributes to a detector reading [1–3]. For example, arrayed waveguide gratings [4] and Vernier filter banks [5] use spectrally selective passbands to separate wavelength channels. In computational spectrometers, each reading can encode a weighted combination of optical powers across the operating band. Different spectral weightings can be realized with multimode spirals [6], disordered photonic lattices [7,8], multi-resonant cavities [9], and dispersion-engineered resonators [10,11]. Programmable interferometric networks allow these weights to be adjusted after fabrication [12–14]. Tuning the optical phases generates a large family of responses from a single circuit, a capability also exploited in optical convolutional spectroscopy [15]. However, the circuit geometry can fundamentally limit the amount of independent spectral information accessible through phase tuning. Even when enough independent responses are available for unique spectral reconstruction, poorly chosen phase settings can substantially amplify measurement noise during reconstruction.

The rank and conditioning of the measurement matrix quantify these two aspects of spectral reconstruction [16]. Each row of the matrix represents the spectral response at one setting. An additional setting increases the rank only when its response lies outside the span of those already measured [9,14]. Even at full column rank, two distinct spectra may produce readings that differ by less than the measurement noise. Regularization can stabilize reconstruction by incorporating prior knowledge of the spectrum [11,12,14], although such knowledge may not always be available or applicable across different spectral profiles. A more fundamental approach is to design the measurement matrix itself to make these spectral differences easier to detect, yet the field still lacks a systematic methodology for guiding both the circuit design and phase optimization.

Here, we develop an analytical framework for engineering rank and conditioning by factorizing the measurement matrix into a spectral basis defined by the optical geometry and a set of programmable weights. When the number of wavelength channels exceeds the basis dimension, we divide the reconstruction into smaller problems [17,18]. Through subspace multiplexing, the same optical encoder can probe successive groups of wavelengths [19], with its settings independently optimized for each group after fabrication to improve conditioning. We implement this framework on a silicon-on-insulator chip comprising a single tunable microring resonator (MRR), three cascaded Mach–Zehnder interferometers (MZIs), and a single photodetector. Our model shows that the three-stage network supports 13 spectral basis functions, yet sampling these functions at six MRR resonances can yield just three independent responses. Phase tuning cannot restore the rank lost through this aliasing. For a given resonance spacing, we derive a criterion for choosing the MZI arm-length differences and stage ordering so that the sampled basis retains full column rank.

Experimentally, the fabricated device achieves full column rank across all 100 groups of six wavelengths using the same eight initial phase configurations. Bayesian optimization (BO) is then employed to select the phase configurations independently for each group, reducing the worst-case column-normalized condition number from 285.41 to 20.24. Using the same nonnegative least squares (NNLS) solver without sparsity or smoothness priors, we reconstruct diverse spectral profiles, such as broadband continua and dense combs with slowly varying envelopes, achieving a resolution of 0.17 nm over a bandwidth of approximately 100 nm. We further showcase the applicability of our approach to complex biomedical sensing tasks. For example, by emulating the spectral response of a tilted fiber Bragg grating (TFBG) biosensor, we accurately track a 60-pm redshift in a dense resonance comb, illustrating the potential for monitoring biomolecular interactions and detecting pathogens. In a Raman-inspired spectrum, both narrow molecular fingerprint peaks and the underlying broadband fluorescence background are faithfully recovered.

## 2. PRINCIPLE AND ANALYSIS

### *2.1 Rank and Conditioning of the Measurement Matrix*

The measurement process of a computational spectrometer can be described by a linear forward model that maps the incident spectrum $x$, discretized into $P$ wavelength channels, to a vector of $M$ intensity readouts $y$ according to

$$y = Ax + n, \tag{1}$$

where $A \in \mathrm{R}^{M \times P}$ is the calibrated measurement matrix and $n$ denotes measurement noise. For a fixed optical encoder, $A$ can be further factorized into a spectral basis matrix $B$ and a coefficient matrix $W$ as

$$A = WB. \tag{2}$$

Figure 1(a) illustrates this factorization scheme. Specifically, the spectral bandwidth and reconstruction grid spacing determine the number of wavelength channels $P$, while the encoder architecture determines the spectral basis dimension $D$. The number of scalar readouts $M$ depends on the number of detector outputs and measurement configurations. Each row of $B \in \mathrm{R}^{D \times P}$ samples one basis function across the wavelength grid. The coefficients in each row of $W \in \mathrm{R}^{M \times D}$ combine these functions into a single spectral response. The number of linearly

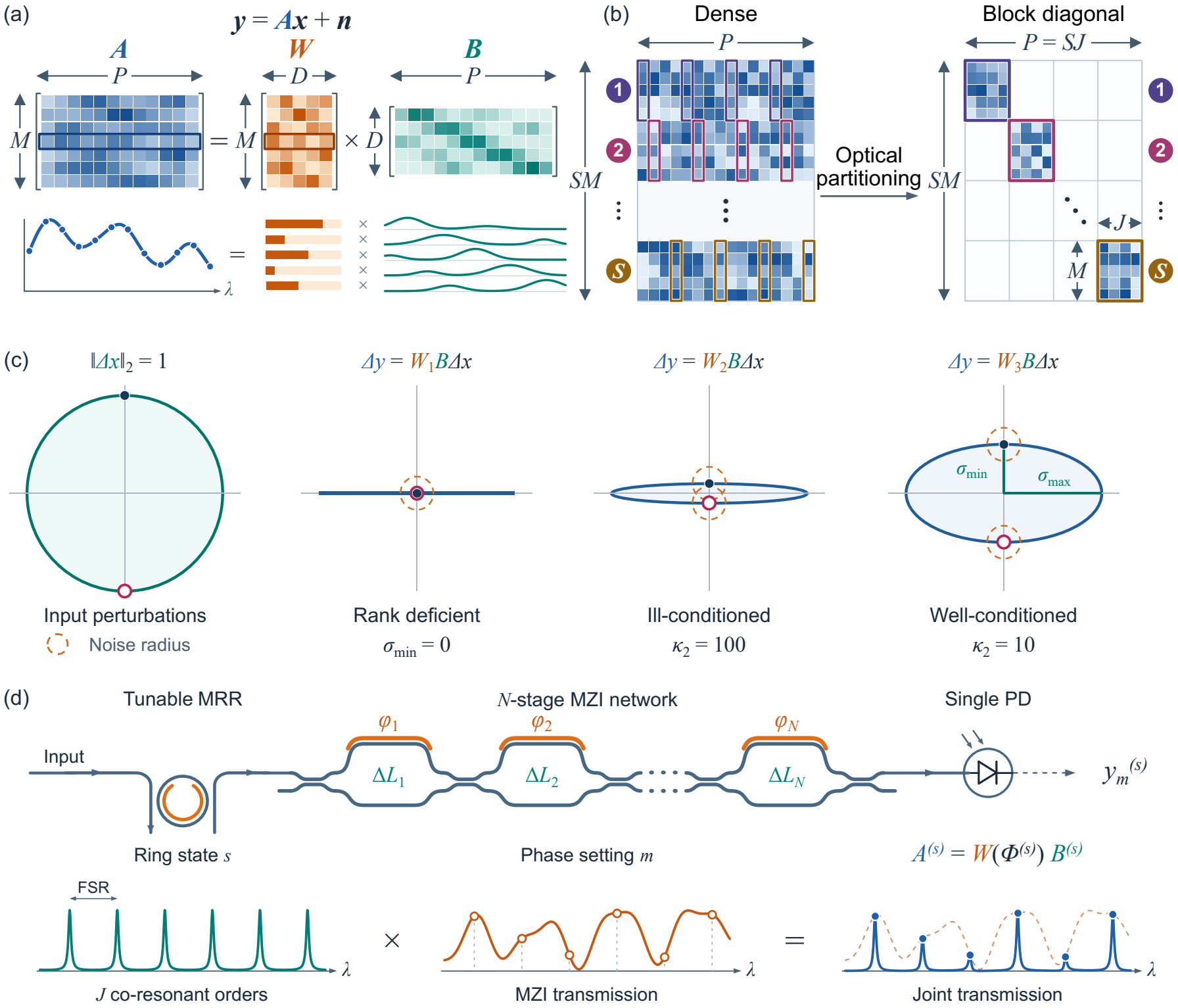

**Fig. 1. Principles of rank and conditioning engineering with subspace-multiplexed spectroscopy.** (a) Factorization of the measurement matrix $A$ into programmable weights $W$ and a fixed spectral basis $B$. (b) Optical partitioning. Matching colors and labels link each illustrated group to its diagonal block. (c) Unit circle of spectral perturbations and its images for three choices of $W$. Filled and open markers track two opposite perturbations and their corresponding readouts. Dashed circles indicate a common noise radius. Ellipse aspect ratios are illustrative. (d) A tunable MRR, a programmable MZI network, and a single photodetector.

independent responses therefore satisfies

$$\text{rank}(A) \leq \min\{\text{rank}(W), \text{rank}(B)\} \leq \min\{M, D, P\}. \tag{3}$$

In theory, unique reconstruction of an arbitrary spectrum requires full column rank, i.e., $\text{rank}(A) = P$. Equation (3) therefore imposes two necessary conditions, $M \geq P$ and $D \geq P$. While the former can be satisfied by acquiring additional measurements, the latter is constrained by the encoder architecture. When $D < P$, at least $P - D$ linearly independent spectral variations $\Delta x$ satisfy $B\Delta x = 0$. Since $WB\Delta x = 0$ for any choice of weights, these variations remain undetectable regardless of the number of measurements.

To overcome the rank limit imposed by a fixed spectral basis, we introduce subspace multiplexing, which partitions the $P$ channels into $S$ disjoint groups of $J$ channels each, with $J \leq D$. A wavelength-selective element sequentially isolates these groups, allowing the same encoder to probe different spectral subspaces. With $M$ readouts per group, we obtain $SM$ readouts in total [Fig. 1(b)]. Under ideal isolation, reordering the channels gives a block-diagonal measurement matrix with $S$ blocks of size $M \times J$. The global rank is the sum of the block ranks. If every block has full column rank, which requires $M \geq J$, the global rank is $SJ = P$, even when the encoder alone has $D < P$.

Even with full column rank, two distinct spectra can produce nearly identical readouts, making their difference difficult to detect in the presence of noise. For a measurement matrix of full column rank, the condition number is defined as $\kappa(\mathrm{A}) = \|\mathrm{A}\| \, \|\mathrm{A}^{\dagger}\|$, where $\mathrm{A}^{\dagger}$ denotes the Moore–Penrose pseudoinverse. For the 2-norm, the condition number is the ratio of the largest to the smallest singular value, $\kappa_2 = \sigma_{\max}/\sigma_{\min}$. Thus, the change in readouts under a spectral perturbation $\Delta x$ can be quantified by

$$\sigma_{\min}(A)\|\Delta x\|_2 \leq \|A\Delta x\|_2 \leq \sigma_{\max}(A)\|\Delta x\|_2. \tag{4}$$

While the condition number characterizes the relative sensitivity of the inverse problem, the smallest singular value determines the maximum amplification of additive measurement noise in unregularized least-squares reconstruction. Consequently, even a well-conditioned measurement matrix can lead to large reconstruction errors if $\sigma_{\min}$ is sufficiently small [16]. A complementary measure of spectral information sums the noise-limited bit depths of the independent spectral modes [20].

To visualize this point, Fig. 1(c) compares three encoder weight matrices $W_1$, $W_2$, and $W_3$ for a fixed $B$. The resulting measurement matrices differ in their condition numbers and smallest singular values. With $W_1$, the measurement matrix is rank deficient, and the two marked perturbations give identical readouts. With $W_2$, the readouts differ, but the noise circles overlap, which means the two measurements remain indistinguishable for sufficiently small $\sigma_{\min}$. The larger minimum singular value of $W_3 B$ keeps the circles apart at the same noise level, so the measurements are distinguishable even in the presence of noise.

## *2.2 Photonic Implementation with Programmable Integrated Circuits*

The measurement matrix decomposition and subspace multiplexing scheme described above can be realized using a variety of photonic architectures. Cascaded MZIs have been widely used for programmable spectral sampling and adaptive spectral resolution [14]. One straightforward implementation is to combine a tunable MRR with the MZI network, as shown in Fig. 1(d). The MRR, with a circumference of $L_{\mathrm{ring}}$, samples the input spectrum at its resonant wavelengths. Tuning the MRR shifts these resonances, enabling different spectral subspaces to be sampled sequentially. The MZIs serve as a programmable optical encoder with arm-length differences $\Delta L_1, \ldots, \Delta L_N$ and phase settings $\phi = (\phi_1, \ldots, \phi_N)^{\top}$. The transmission of a single MZI is given by

$$T_1(\lambda, \phi_1) = \tfrac{1}{2}[1 + \cos(\beta(\lambda)\Delta L_1 + \phi_1)]. \tag{5}$$

Here, $\beta(\lambda)$ is the propagation constant. The cascaded system transmission can be written as

$$T_{\mathrm{cascaded}}(\lambda, \phi) = w_0(\phi) + \sum_{k=1}^{C_N} \left[ w_{c,k}(\phi) \cos(\beta(\lambda)L_k) + w_{s,k}(\phi) \sin(\beta(\lambda)L_k) \right], \tag{6}$$

where $L_k$ denotes the $k$th positive interfering path difference and $C_N$ is the total number of such path differences, obeying $C_1 = 1$, $C_2 = 2$ and $C_N = 2C_{N-1} + 2C_{N-2}$ for $N \geq 3$ (see Eq. (S6) in Supplement 1). The spectral basis dimension $D$ is $2C_N + 1$, with a sine term and a cosine term for each $k$ plus a DC component. Equation (6) explicitly decouples the spectral basis functions from their programmable coefficients. For a set $\Phi$ of $M$ configurations, the measurement matrix of the cascaded MZIs can therefore be expressed as

$$A_{\mathrm{MZI}}(\Phi) = W(\Phi)B, \tag{7}$$

where $W(\Phi) \in \mathrm{R}^{M \times (2C_N+1)}$, $B \in \mathrm{R}^{(2C_N+1) \times P}$. According to Eq. (3), an upper bound on the rank of $A_{\mathrm{MZI}}$ is $2C_N + 1$. For example, when there are three stages, $C_3 = 6$ and $D = 2C_3 + 1 = 13$. This value of $D$ is typically smaller than the number of channels $P$. As discussed before, this rank limitation can be overcome by subspace multiplexing.

In our implementation, the MRR selects a distinct group of $J$ co-resonant wavelengths at each of its $S$ ring settings. For setting $s$, a single photodetector (PD) measures the sum of the selected powers weighted by the MZI transmission. We apply $M$ phase configurations per setting to obtain $SM$ readouts in total. The corresponding $M \times J$ block is

$$A^{(s)} = W\left(\Phi^{(s)}\right)B^{(s)}, \tag{8}$$

where $B^{(s)} \in \mathrm{R}^{(2C_N+1)\times J}$ is the basis sampled at the selected resonances and $W\left(\Phi^{(s)}\right) \in \mathrm{R}^{M\times(2C_N+1)}$ gives the weights. Full column rank requires $M \geq J$, $\mathrm{rank}\left(B^{(s)}\right) = J$, and weights $W\left(\Phi^{(s)}\right)$ that preserve the independence of the columns of $B^{(s)}$.

A key advantage of the programmable MZI network is that it allows us to actively control the condition number of $A^{(s)}$ by tuning the phase configurations $\Phi^{(s)}$. The condition number $\kappa_2$ of $A^{(s)}$ depends on both the relative gains of the co-resonant orders and the similarity of their response patterns. To favor distinct patterns irrespective of gain, we minimize $\kappa_c$, the 2-norm condition number after scaling each column to unit norm. For each sampled basis $B^{(s)}$, we select the $M$ phase configurations by solving

$$\underset{\Phi^{(s)}}{\mathrm{minimize}} \;\; \kappa_c\left(W\left(\Phi^{(s)}\right)B^{(s)}\right) \quad \text{subject to} \;\; \phi_m^{(s)} \in \mathcal{F}, \;\; m = 1, \ldots, M, \tag{9}$$

where $\mathcal{F}$ is the set of phase configurations accessible on chip. For a small library of measured MZI spectra, we can evaluate all subsets of $M$ configurations. Where the objective is smooth, gradient descent or Newton’s method with a backtracking line search can refine the phases locally in a transfer matrix model. On chip, each new configuration requires a measurement, and the mapping from voltage settings to $\phi_m^{(s)}$ is not necessarily differentiable. We therefore use Bayesian optimization (BO) to select the next configuration by maximizing the expected reduction in $\kappa_c$ given the measured responses [21].

For the selected configurations, we recover each subspace spectrum $\mathrm{x}^{(s)}$ from its $M$ single-detector readouts $\mathrm{y}^{(s)}$ via unregularized nonnegative least squares (NNLS) [22],

$$\hat{x}^{(s)} = \underset{x \geq 0}{\arg\min} \parallel A^{(s)}x - y^{(s)} \parallel_2^2. \tag{10}$$

We subsequently reassemble the $S$ subspace estimates onto the full $P$-channel wavelength grid without sparsity or smoothness priors.

## 3. IMPLEMENTATION AND EXPERIMENTAL CHARACTERIZATION

### *3.1 Spectral Basis Rank and the Effect of Stage Ordering*

Following the analysis in Section 2.2, we choose six co-resonant orders ($J = 6$) for our experimental demonstration. Since a two-stage MZI network only provides a spectral basis of dimension five, a three-stage MZI network is the simplest configuration that can support a full-column-rank measurement matrix for all six orders.

In practice, the periodic sampling imposed by the MRR may cause aliasing between distinct spectral basis functions of the MZI network. Figure 2(a) exemplifies an extreme case in which two MZI fringes with different periods yield identical values at all sampled wavelengths. Such aliasing reduces the number of independent spectral basis functions and can lead to rank deficiency that cannot be overcome by phase tuning. The MZI arm-length differences and stage ordering must therefore be jointly designed in relation to the MRR free spectral range. The aliasing length can be defined by $L_{\mathrm{alias}} = n_{\mathrm{g,ring}}L_{\mathrm{ring}}/n_{\mathrm{g,MZI}}$. A path difference $L$ gives a phase increment of $2\pi L/L_{\mathrm{alias}}$ per resonance spacing. For uniform sampling in $\beta$, $B^{(s)}$ has full column rank when the phase increments, including zero, take at least $J$ distinct values modulo $2\pi$. For three stages, the signed path differences take the form of $\pm\Delta L_1 \pm \Delta L_3$ and $\pm\Delta L_1 \pm \Delta L_2 \pm \Delta L_3$, as shown in Eq. (S7) of Supplement 1. Consequently, to mitigate aliasing, $\Delta L_2$ should be chosen sufficiently far from integer multiples of $L_{\mathrm{alias}}$.

Figure 2(b) compares a rank-deficient example with the fabricated geometry in the balanced-coupler model. Each marker represents a signed path difference. Its angle on the unit circle gives the phase increment between successive resonances. In the aliased example, the arm-length differences follow the sequence $[1,2,3]L_{\text{alias}}/6$. The resulting phase increments occupy just three angles on the unit circle, so the fringes repeat every three orders. The last three columns of $B^{(s)}$ therefore repeat the first three, giving a rank of 3.

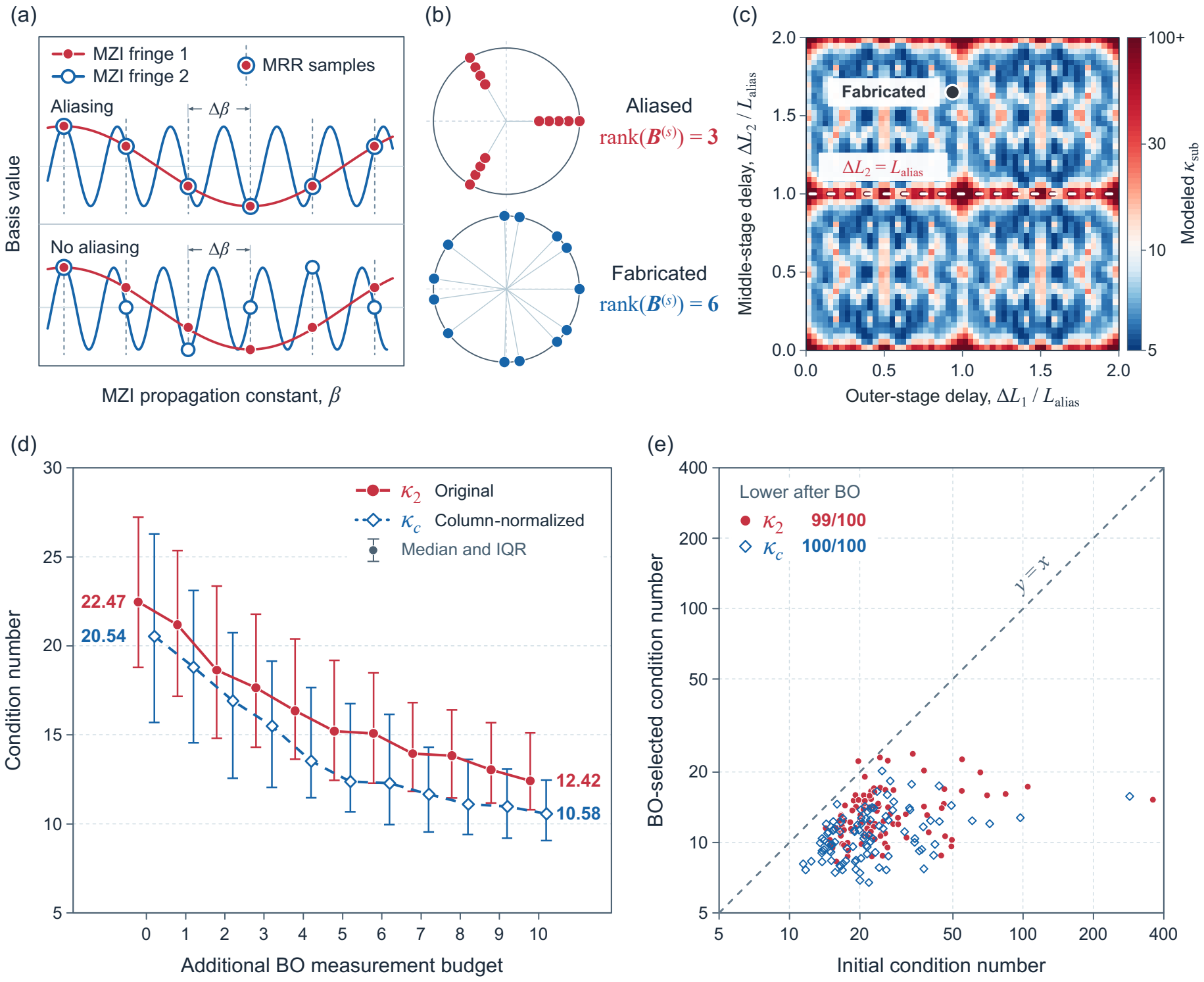

**Fig. 2. Stage ordering and programmable conditioning.** (a) Two distinct MZI fringes sampled at six MRR resonances yield identical (top) or distinct (bottom) sequences. (b) Phase increments on the unit circle and the corresponding ranks of $B^{(s)}$ for an aliased geometry (top) and the fabricated network (bottom). (c) Modeled condition number versus the first- and second-stage arm-length differences. The dot indicates the fabricated geometry, and the white dashed line marks $\Delta L_2 = L_{\text{alias}}$, which corresponds to a rank-deficient configuration. (d) Median condition numbers across 100 subspaces at each BO measurement budget. Capped bars span the interquartile range (IQR). (e) BO-selected versus initial condition numbers for each subspace on logarithmic axes. Points below the dashed line indicate a decrease. In (d) and (e), filled circles denote $\kappa_2$ for the original matrices, and open diamonds denote $\kappa_c$ for the column-normalized matrices.

Following this design criterion, we arranged the three MZI stages such that the middle-stage arm-length difference is well separated from integer multiples of $L_{\text{alias}}$. The resulting network exhibits 13 distinct phase increments modulo $2\pi$, giving the sampled basis full column rank for all six co-resonant orders [Fig. 2(b)]. We then vary $\Delta L_1$ and $\Delta L_2$ in the model while keeping $\Delta L_3$ unchanged to examine how these design choices affect the rank [Fig. 2(c)]. At $\Delta L_2 = L_{\text{alias}}$, the middle-stage phase advances by a full cycle between successive resonances. The resulting five-mode ceiling explains the horizontal band of high condition numbers. Meanwhile, no such band extends along $\Delta L_1 = L_{\text{alias}}$, where six independent modes can still survive. On our chip, the delay closest to $L_{\text{alias}}$ occupies the first stage, leaving the middle stage furthest away from $L_{\text{alias}}$.

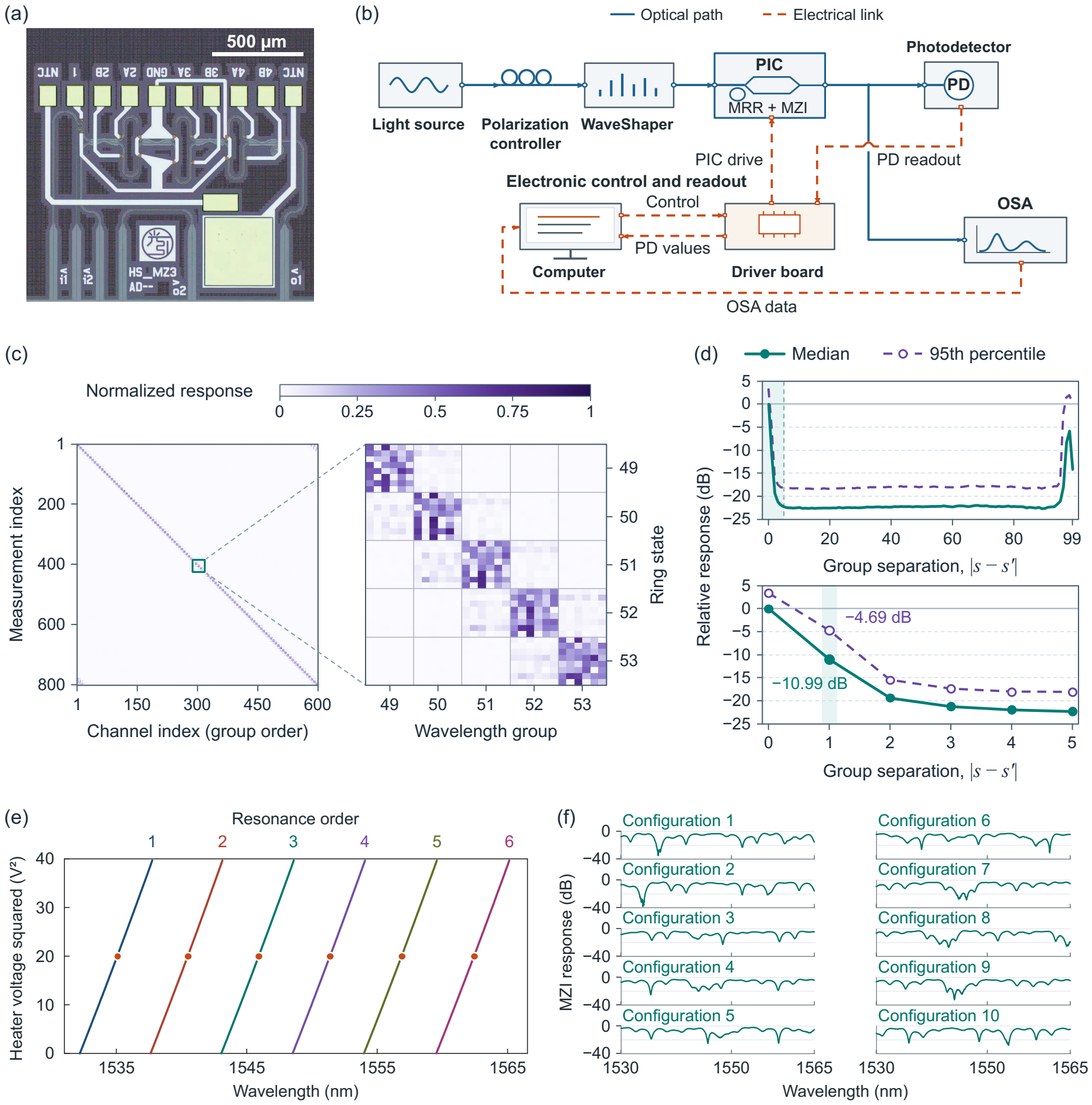

**Fig. 3. Device characterization and calibration.** (a) Micrograph of the silicon photonic chip with a 500 µm scale bar. (b) Experimental setup with a fiber polarization controller. (c) The $800 \times 600$ calibration matrix and an enlarged view of subspaces 49–53. (d) Median and 95th percentile of the relative response versus group separation, referenced to the median within the diagonal blocks. (e) Thermal tuning of six microring resonance orders. Dots mark a common heater setting. (f) Measured transmission spectra for ten MZI configurations.

### *3.2 Per-Subspace Bayesian Optimization and Measured Conditioning*

We independently minimize the column-normalized condition number $\kappa_c$ at each of the 100 MRR settings using BO, starting from the same eight combinations of MZI heater voltages. At each iteration, we sample the predictive distributions to identify the voltage combination expected to yield the largest reduction in $\kappa_c$ by replacing a single row of the measurement matrix. Each candidate is experimentally evaluated on chip and accepted if it reduces $\kappa_c$ by at least 0.2%, and $\kappa_c \leq 8$ is the convergence criterion.

Figure 2(d) shows how both condition numbers vary with the number of additional measurements allowed per subspace. The median $\kappa_c$ falls from 20.54 at the initial settings to 12.39 with up to five additional measurements and 10.58 with up to ten. Although BO targets only $\kappa_c$, the median $\kappa_2$ also falls, from 22.47 to 15.21 and then to 12.42. Over the same interval, the interquartile range of $\kappa_c$ narrows from 10.57 to 3.41, and its maximum falls from 285.41 to 20.24.

Compared with the shared initial configurations, the BO-selected configurations reduce $\kappa_c$ in all 100 subspaces and $\kappa_2$ in 99 [Fig. 2(e)], while all 100 local $8 \times 6$ matrices retain full column rank throughout. For the column-normalized matrices, the median of the smallest singular values increases from 0.106 to 0.207 (Table S2 in Supplement 1). Thus, for a fixed sampled basis $B^{(s)}$, reconfiguring $W(\Phi^{(s)})$ in Eq. (8) greatly improves the distinguishability of the most weakly encoded combinations of spectral powers.

### *3.3 Device Characterization and System Calibration*

Figure 3(a) shows the fabricated chip, with titanium nitride (TiN) heaters symmetrically positioned on both arms of each MZI. In the experimental setup [Fig. 3(b)], we use a programmable waveshaper to tailor the broadband output of an amplified spontaneous emission (ASE) source to generate test spectra with prescribed profiles. The shaped light is then coupled into the chip for spectral reconstruction.

During offline calibration, the unshaped ASE spectrum illuminates the chip directly, and a high-resolution commercial optical spectrum analyzer (OSA) records the transmitted spectra. For each MRR setting, we store the eight heater-voltage vectors selected in Section 3.2 and their measured transmission spectra in a lookup table. These spectra form the calibrated global measurement matrix, which exhibits an approximately block-diagonal structure when the channels are ordered by wavelength group [Fig. 3(c)]. As shown in Fig. 3(d), the median relative response falls to −10.99 dB for adjacent wavelength groups and approximately −22 dB for most larger group separations. The rise near the maximum group separation is consistent with the spectral overlap of adjacent resonance orders at opposite ends of the tuning range.

In spectral reconstruction, the waveshaper synthesizes test spectra, and the single PD records the total power. Within the calibrated window, thermally tuning the MRR redshifts all six resonances linearly with the squared heater voltage ($V^2$) [Fig. 3(e)], defining $S = 100$ wavelength groups (a 600-point grid). Reconfiguring the three MZI stage voltages produces distinct wavelength-dependent transmission envelopes across the same window, as illustrated by ten representative spectra in Fig. 3(f).

## 4. EXPERIMENTAL SPECTRAL RECONSTRUCTION

### *4.1 Reconstruction of Diverse Spectral Profiles*

We first evaluate the spectrometer’s response to narrowband inputs using laser signals at different wavelengths spanning approximately 100 nm, as shown in Fig. 4(a). We then generate a group of continuous, broadband inputs with various profiles using the waveshaper. Without sparsity or smoothness priors, the reconstructions closely reproduce both broad passband plateaus and deep inter-lobe valleys, achieving a relative $L_2$ error $\varepsilon = \| \hat{x} - x_{\text{ref}} \|_2 / \| x_{\text{ref}} \|_2$ of 0.0385 for the mesa-island spectrum [Fig. 4(b)], 0.0763 for the sinusoidal spectrum [Fig. 4(c)], and 0.0678 for the asymmetric-ridge spectrum [Fig. 4(d)].

Figure 4(e) compares the reconstruction in Fig. 4(d) with that obtained using an ill-conditioned set of MZI configurations. The control trace has a relative error of $\varepsilon = 0.3367$ and shows spurious oscillations in the low-intensity regions. The BO selection process contributes significantly to reconstruction precision.

To evaluate spectral resolution, we program a single spectrum containing a series of peak pairs with progressively decreasing peak separations [Fig. 4(f), left]. For the wider pairs, both the peak positions and relative intensities are accurately recovered. In the zoomed view [Fig. 4(f), right], the reconstruction of the input doublet at 1554.165 and 1554.340 nm ($\Delta\lambda \approx 0.17$ nm) shows a clear central dip of 22% relative to the weaker peak, whereas narrower pairs at longer wavelengths begin to merge. These results demonstrate the subnanometer resolution of our spectrometer.

We next examine spectra with features spanning multiple wavelength scales using the same solver. Figure 4(g) presents a multi-peak spectrum comprising several clusters of closely spaced peaks with varying amplitudes, irregular peak separations, and intensity variations between clusters. The raw NNLS estimates closely follow the reference spectrum, accurately recovering the positions and relative intensities of individual peaks within each cluster. Even in the low-intensity regions between clusters, the reconstruction preserves subtle baseline fluctuations and weaker spectral features.

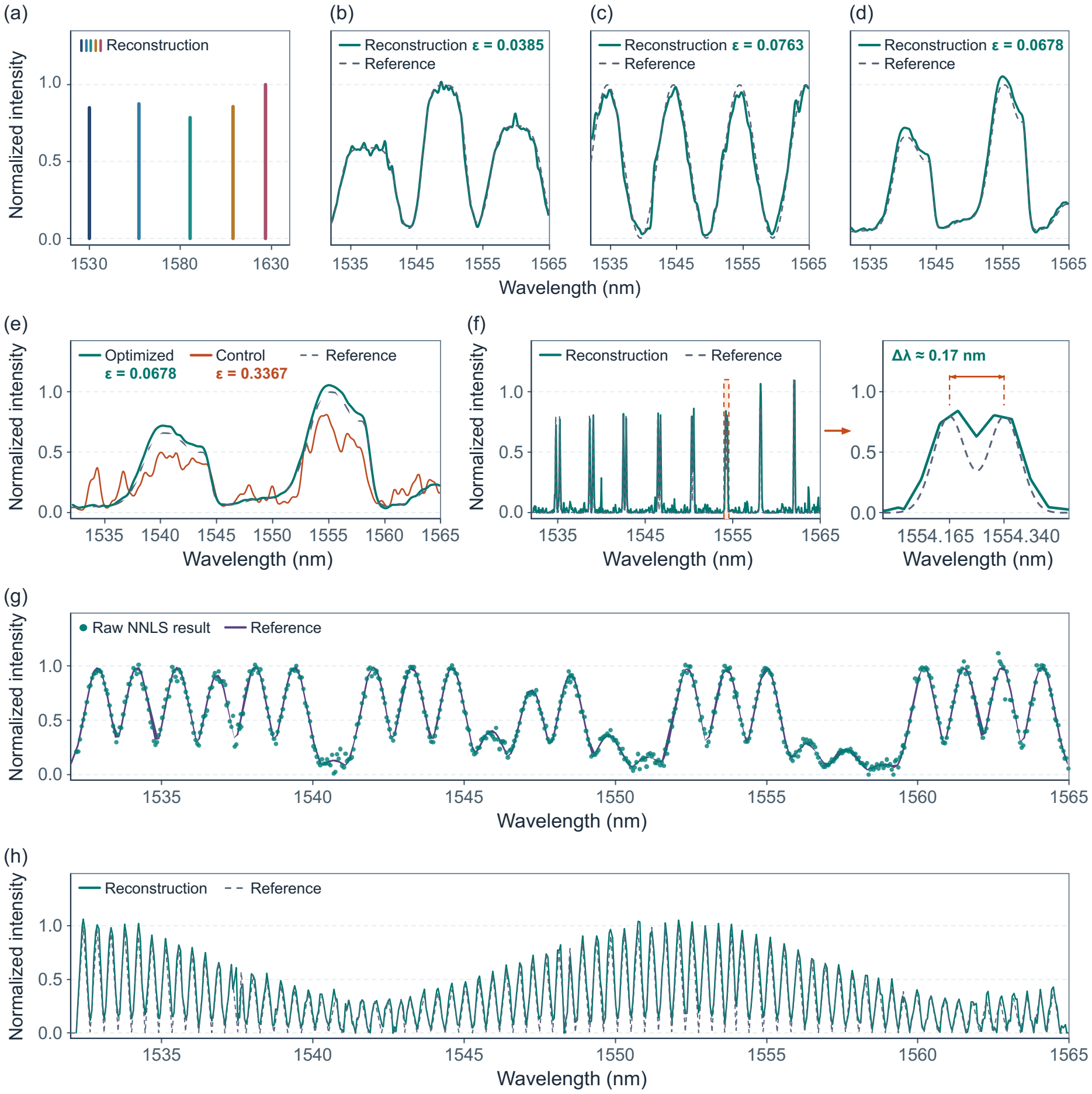

**Fig. 4. Experimental spectral reconstruction.** (a) Five sequential single-line laser measurements. (b–d) Reconstruction of mesa-island, sinusoidal, and asymmetric-ridge spectra, respectively. (e) Comparison of optimized and ill-conditioned configurations for the spectrum in (d). (f) Peak pairs with decreasing spacing and a close-up of the pair separated by 0.17 nm. (g) Raw NNLS estimates (dots) and reference (line) for a multi-peak spectrum. (h) A dense spectral comb with a slowly varying envelope.

As a more challenging example, Fig. 4(h) presents a dense periodic comb with a designed sinusoidal envelope. Despite the high density of spectral features, the reconstruction captures both the individual comb peaks and intervening troughs, while also reproducing the broadband envelope across the entire operating band. To the best of our knowledge, this is the first demonstration of pointwise reconstruction of spectra of such density and complexity using a single-detector integrated spectrometer without relying on sparsity or smoothness priors [11,14,23,24].

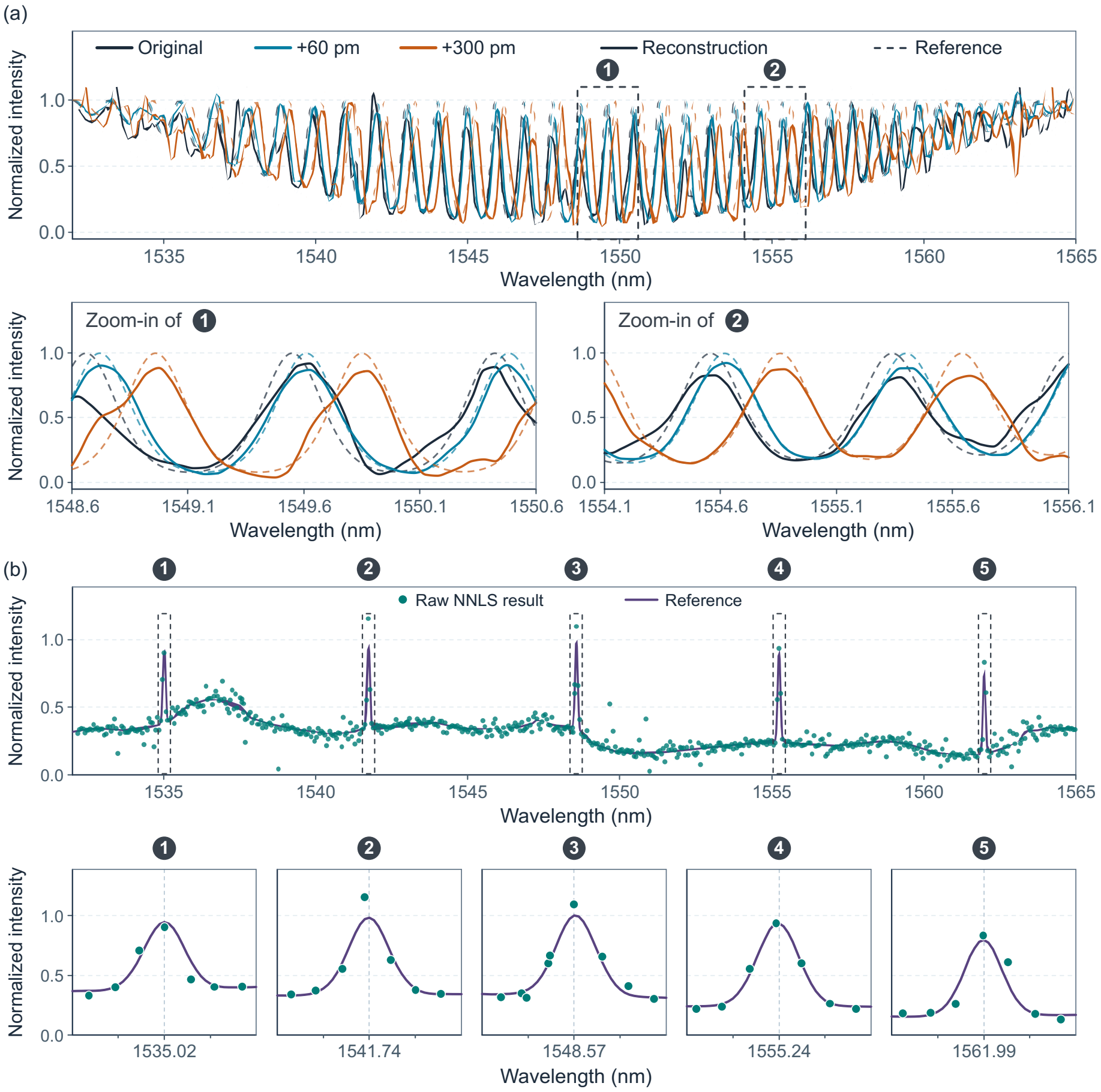

**Fig. 5. Illustration of potential biomedical sensing applications.** (a) Reconstructed and reference spectra of a comb modeled on a tilted fiber Bragg grating, with programmed shifts of 0, +60, and +300 pm. The two enlarged views correspond to windows 1 and 2. (b) Raw NNLS estimates (dots) and measured reference (line) for a Raman-inspired spectrum. The five enlarged views correspond to windows 1–5, each spanning $\pm 0.20$ nm about the corresponding reference peak.

## *4.2 Demonstrations of Biomedical Sensing Applications*

Spectroscopy finds widespread applications in biomedical sensing, including tissue oxygenation monitoring, metabolite quantification, pathogen detection, biomolecular interaction analysis, and tissue characterization. The spectral features of interest vary considerably across these applications, encompassing broad absorption bands, fluorescence emission profiles, subtle resonance shifts in fiber-optic biosensors [25], and narrow Raman peaks superimposed on a broadband fluorescence background [26]. Here, we demonstrate the applicability of our spectrometer to two representative biomedical sensing scenarios using programmed spectra and the same solver.

First, we consider bacterial detection using fiber-optic biosensors. For example, the binding of Helicobacter pylori to antibodies immobilized on a plasmonic fiber probe alters the local refractive index, resulting in a concentration-dependent shift in the resonance wavelength and attenuation of local peaks [27]. In tilted fiber Bragg gratings (TFBGs), variations in the surrounding refractive index modify the effective indices of the cladding modes, leading to wavelength shifts of the closely spaced resonances that form a dense spectral comb [28].

Accordingly, we generate a TFBG-like comb spectrum and introduce controlled redshifts of 60 and 300 pm [Fig. 5(a)]. The enlarged views show that both redshifts are clearly distinguishable, even though the smaller shift is comparable to the sampling interval of approximately 55 pm. Cross-correlation with the unshifted spectrum yields redshifts of 62 and 296 pm, corresponding to absolute errors of only 2 and 4 pm (i.e., relative errors of 3.33% and 1.33%), respectively.

Our second example draws on Raman spectroscopy, which provides molecular fingerprints through the inelastic scattering of light by molecular vibrations [26]. In proteins, for example, the ring-breathing vibration of phenylalanine residues gives rise to a sharp peak near 1003 $cm^{-1}$, while the amide I band arises predominantly from C=O stretching in the peptide backbone [29]. Meanwhile, the excitation light can also induce autofluorescence from endogenous fluorophores in biological tissues, producing a broad, slowly varying background that can obscure weak Raman peaks. To emulate these spectral characteristics, we program a Raman-inspired spectrum comprising five narrow peaks superimposed on a broadband baseline [Fig. 5(b)]. Such spectra present a particular challenge for regularized computational spectrometers, as sparsity penalties can distort the broadband baseline, whereas smoothness penalties can broaden the narrow peaks. Earlier approaches to mixed spectra have used separate penalties for sparse and smooth components [11,14]. Here, the same group-wise solver simultaneously recovers all five peaks and the underlying baseline without imposing sparsity or smoothness priors.

## 5. CONCLUSION

We factorize the measurement matrix of a programmable interferometer into a geometry-defined spectral basis and a reconfigurable coefficient matrix. Subspace multiplexing overcomes the rank limitation by reusing the same basis across wavelength groups. Therefore, we are able to engineer the rank and condition number independently in integrated photonic chips. Experimentally, we demonstrate a silicon photonic spectrometer comprising a single tunable MRR and a three-stage MZI network within a core optical footprint of 0.4 $mm^2$ as a simple implementation of the proposed framework. The MZI phases are configured on the fabricated chip using Bayesian optimization to minimize the column-normalized condition number $\kappa_c$ independently for each subspace. From the initial settings to the final BO selection, the median $\kappa_c$ fell from 20.54 to 10.58, and the median $\kappa_2$ of the original matrices fell from 22.47 to 12.42. Using a single photodetector and unregularized NNLS, we accurately reconstruct diverse spectral profiles and demonstrate the potential of our approach for biomedical sensing applications without imposing sparsity or smoothness priors. Collectively, these results highlight rank and conditioning as key design criteria for high-fidelity integrated spectrometers.

### Funding

This research was mainly supported by GlitterinTech Ltd but also received support from the UK EPSRC through project QUDOS (EP/T028475/1).

### Disclosures

The authors declare no conflicts of interest.

### Data Availability

Data underlying the results presented in this paper may be obtained from the corresponding author upon reasonable request.

### Supplemental Document

See Supplement 1 for supporting content.